\documentclass[aps,twocolumn]{revtex4}
\usepackage{amssymb,amsmath,graphicx,graphics,color,amsfonts}

\usepackage{lmodern}
\usepackage{amsmath,amssymb,amsfonts,bm,mathtools}
\usepackage{graphicx}
\usepackage{booktabs,array,multirow}
\usepackage{enumitem}
\usepackage{microtype}
\usepackage{comment}
\usepackage{siunitx}
\usepackage{xcolor}
\usepackage{caption}
\usepackage{subcaption}
\usepackage{tikz}
\usetikzlibrary{decorations.markings,arrows.meta,bending}
\usepackage{float}
\usepackage{pgf}
\usepackage{import}
\usepackage{hyperref}
\usepackage{bbm}

\newcommand{\ket}[1]{|#1\rangle}
\newcommand{\bra}[1]{\langle#1|}

\newcommand{\eq}[2]{\begin{equation} \label{#1} #2 \end{equation}}

\newcommand{\integrale}{\int_{-\infty}^{+\infty}}

\begin{document}

\title{Entanglement Harvesting with a Minimum Observable Length}
\author{Oliver Ferguson}
\author{Fabio Biancalana}
\affiliation{Institute of Photonics and Quantum Sciences (IPaQS), School of Engineering and Physical Sciences, Heriot-Watt University, EH14 4AS Edinburgh, UK}

\begin{abstract}
Many approaches to quantum gravity suggest that nature has a smallest resolvable length. We study how such a length affects entanglement harvesting, the extraction of vacuum entanglement by two local probes. The minimal length enters through a quartic correction to the dispersion relation of a massless scalar field, built on a curved momentum space so that Lorentz invariance survives in deformed form, and the field is probed by two Unruh--DeWitt detectors in uniform antiparallel acceleration. To first order in the deformation, the minimal length multiplies each frequency component of the local noise and of the nonlocal correlations by the same factor, while leaving the thermal character of the Unruh effect intact. As a result, the boundary of the harvesting region is unaffected, whereas the amount of harvested entanglement increases for superluminal deformations and decreases for subluminal ones. The disjoint harvesting regions that appear for strongly subluminal deformations arise only where the perturbative description breaks down.
\end{abstract}

\maketitle

\section{Introduction}

The vacuum of a relativistic quantum field is far from empty. According to the Reeh--Schlieder theorem~\cite{ReehSchlieder1961}, the states obtained by acting on the vacuum with operators localised in any open region, however small, are dense in the whole Hilbert space. This remarkable property is a direct expression of the strong entanglement of the vacuum between a region and its complement~\cite{Witten2018}. Field observables in spacelike separated regions are indeed entangled, strongly enough to violate Bell inequalities~\cite{SummerWerner1985}. Valentini~\cite{Valentini1991}, and later Reznik and collaborators~\cite{Reznik2003, ReznikEtAl2005}, realised that this entanglement can be transferred to a pair of initially uncorrelated probes, each of which couples to the field only locally. The protocol is now known as \textit{entanglement harvesting}~\cite{PozasKerstjensMartinMartinez2015}. It is usually formulated with Unruh--DeWitt detectors~\cite{Unruh1976, DeWitt1979}, two-level systems that capture the essential physics of atoms interacting with light~\cite{PozasKerstjensMartinMartinez2016}. The amount of entanglement that two such detectors can extract depends on their state of motion~\cite{Salton2015, Koga2019, Liu2022}, on the curvature of spacetime~\cite{MartinMartinezandMenicucci2014, Henderson2018} and even on its topology~\cite{MartinMartinezSmithTerno2016, HendersonEtAl}. The detectors therefore act as small antennas that read out the entanglement structure of the vacuum.

It is natural to ask whether this structure changes at very short distances. A minimal resolvable length appears in almost every approach to quantum gravity~\cite{Garay1995, Hossenfelder2013}. In string theory it emerges from high-energy string scattering~\cite{GrossMende1988, AmatiCiafaloniVeneziano1989, ChangLewisMinicTakeuchi2011}. In loop quantum gravity it follows from the discrete spectra of the area and volume operators~\cite{RovelliSmolin1995}. Gedanken experiments involving micro black holes lead instead to generalised uncertainty principles~\cite{Maggiore1993, KempfManganoMann1995, Scardigli1999}. A simple phenomenological way to encode such a length is to modify the energy--momentum dispersion relation at momenta comparable to the inverse of the minimal length. Taken alone, a modified dispersion relation singles out a preferred frame. Lorentz symmetry can nevertheless survive in a deformed form if momentum space is curved, as in doubly special relativity~\cite{AmelinoCamelia2000, MagueijoSmolin2002} and relative locality~\cite{AmelinoCameliaFreidel2011, Amelino-Camelia2011}.

Particle detectors are natural tools for looking for low-energy imprints of such high-energy structure. Modified dispersion relations can leave surprisingly large signatures in the response of even a single detector~\cite{HusainLouko2016}, and minimal-length corrections to the Unruh effect and to the excitation of accelerated atoms have been studied in several models~\cite{Agullo2008, NicoliniRinaldi2011, DaviesTee2023, WangLong2025}. Davies and Tee recently constructed the two-point function of a scalar field on a curved momentum space that reproduces a quartic dispersion relation while keeping the theory Lorentz invariant, and applied it to the thermal vacuum and the Casimir effect~\cite{DaviesTee2024}. On the harvesting side, a minimal length has so far been modelled through bandlimited fields~\cite{HendersonMenicucci2020, FunaiMenicucci2024}, which make the coupling between detector and field effectively nonlocal.

In this work we bring these two lines of research together. We ask how the Davies--Tee deformation changes the entanglement that two uniformly accelerated detectors can harvest. We choose antiparallel acceleration. The detectors then sit in opposite Rindler wedges and can never signal to each other, so any entanglement they acquire is genuinely harvested from the vacuum~\cite{Salton2015, TjoaMartinMartinez2021}. To first order in the deformation the problem takes a remarkably simple form. In Fourier space, the minimal length multiplies each frequency component of the local noise and of the nonlocal correlations by one and the same factor, while the thermal factor of the Unruh effect is left intact. This single observation explains our main findings. The boundary of the harvesting region is the same as in the undeformed theory; superluminal (subluminal) deformations increase (decrease) the harvested entanglement; and the apparent fragmentation of the harvesting region for strongly subluminal deformations appears exactly where the linear theory stops being reliable.

The paper is organised as follows. In Sec.~\ref{sec:Reduced-Final-State} we review the harvesting protocol. In Sec.~\ref{sec:Modified-Wightman-Function} we introduce the curved momentum space and the modified Wightman function. In Sec.~\ref{sec:Results} we present our results, and in Sec.~\ref{sec:Conclusion} we summarise and discuss future directions. The technical details are collected in Appendices~\ref{app:P} and~\ref{app:X}. We use natural units, $\hbar=c=k_{\rm B}=1$.

\section{Entanglement harvesting}
\label{sec:Reduced-Final-State}

Two observers, Alice ($A$) and Bob ($B$), each carry a pointlike Unruh--DeWitt detector~\cite{Unruh1976, DeWitt1979}: a two-level system with ground state $\ket{0}$, excited state $\ket{1}$ and energy gap $\Omega$. Each detector couples to the field along its worldline $\mathbf{x}_i(\tau_i)$, parametrised by its proper time $\tau_i$, with $i\in\{A,B\}$. The interaction Hamiltonian is
\begin{equation}\label{eq:int_ham}
    \hat{H}_{i}(\tau_i) = \lambda\, \chi(\tau_i)\,\hat{\mu}_i(\tau_i) \otimes \hat{\phi}(\mathbf{x}_i(\tau_i)),
\end{equation}
where $\lambda$ is a small coupling constant and $\hat{\mu}_i(\tau)=e^{i\Omega\tau}\ket{1}\bra{0}_i+e^{-i\Omega\tau}\ket{0}\bra{1}_i$ is the monopole operator. The two detectors are identical and are switched on and off smoothly by the Gaussian
\begin{equation}\label{eq:switch_func}
    \chi(\tau)= \exp\left(-\frac{\tau^2}{T^2}\right),
\end{equation}
which keeps the interaction active for a time of order $T$ around $\tau=0$. The Gaussian is a convenient rather than a necessary choice, and other temporal profiles can be engineered to enhance harvesting~\cite{MoroteBalboaPerche2026}. All the analytical results below refer to Eq.~\eqref{eq:switch_func}.

Since the two detectors carry different proper times, we write the total interaction with respect to a common coordinate time $t$,
\begin{equation}\label{eq:total_interaction}
    \hat{H}_I(t) = \sum_{i\in\{A,B\}} \frac{d\tau_i}{dt}\,\hat{H}_i(\tau_i(t)).
\end{equation}
The evolution operator $\hat{U}=\mathcal{T}\exp[-i\int dt\, \hat{H}_I(t)]$ is then expanded in powers of the coupling,
\begin{align}\label{eq:Dyson_Expansion}
    \hat{U} &= \mathbbm{1} + \hat{U}^{(1)}+\hat{U}^{(2)} +\mathcal{O}(\lambda^3),\nonumber\\
    \hat{U}^{(1)} &= -i\integrale dt\, \hat{H}_I(t), \nonumber\\
    \hat{U}^{(2)} &= -\integrale dt \int_{-\infty}^t dt'\,  \hat{H}_I(t) \hat{H}_I(t').
\end{align}

The detectors start in their ground states and the field in its vacuum state, $\hat{\rho}_0 = \ket{0}\bra{0}_A\otimes\ket{0}\bra{0}_B \otimes\ket{0}\bra{0}_\phi$. After the interaction we trace out the field, $\hat{\rho}_{AB}=\text{Tr}_{\phi}( \hat{U}\hat{\rho}_0\hat{U}^\dagger)$, and obtain~\cite{PozasKerstjensMartinMartinez2015}
\begin{equation}\label{eq:final_state}
     \hat{\rho}_{AB} = \begin{pmatrix}
1-P_A-P_B & 0 & 0 & X \\
0 & P_B & C & 0 \\
0 & C^* & P_A & 0 \\
X^* & 0 & 0 & 0 \\
\end{pmatrix} + \mathcal{O}(\lambda^4)
\end{equation}
in the basis $\{ \ket{0}_A\ket{0}_B,\ket{0}_A\ket{1}_B,\ket{1}_A\ket{0}_B,\ket{1}_A\ket{1}_B \}$. Terms of odd order in $\lambda$ vanish because the vacuum is a Gaussian state with zero mean. The second-order matrix elements are
\begin{align}\label{eq:matrix_elements}
    P_i &= \lambda^2 \integrale d\tau \integrale d\tau'\, \chi(\tau)\chi(\tau')\, e^{-i\Omega(\tau-\tau')} \nonumber\\
    &\quad\times W\left(\mathbf{x}_i(\tau),\mathbf{x}_i(\tau')\right), \nonumber\\
     C &= \lambda^2 \integrale d\tau_A \integrale d\tau_B\, \chi(\tau_A)\chi(\tau_B)\, e^{-i\Omega(\tau_A-\tau_B)} \nonumber\\
     &\quad\times W\left(\mathbf{x}_A(\tau_A),\mathbf{x}_B(\tau_B)\right), \nonumber\\
     X &= -\lambda^2 \integrale d\tau_A\integrale d\tau_B \, \chi(\tau_A)\chi(\tau_B)\, e^{-i\Omega(\tau_A+\tau_B)} \nonumber \\
     &\quad\times \Big[\theta\big(t(\tau_B) -t(\tau_A)\big)\,W\left(\mathbf{x}_A(\tau_A),\mathbf{x}_B(\tau_B)\right) \nonumber \\
     &\qquad+ \theta\big(t(\tau_A) -t(\tau_B)\big)\,W\left(\mathbf{x}_B(\tau_B),\mathbf{x}_A(\tau_A)\right) \Big],
\end{align}
where $\theta$ is the Heaviside step function, evaluated with the coordinate time, and
\begin{equation}\label{eq:wightman_function}
    W\left(\mathbf{x},\mathbf{x}'\right) = \bra{0}\hat{\phi}(\mathbf{x})\hat{\phi}(\mathbf{x}')\ket{0}_\phi
\end{equation}
is the Wightman function, evaluated along the worldlines of the detectors.

Each matrix element has a simple physical meaning. $P_i$ is the probability that detector $i$ is excited by the field on its own: it is the local noise, which for an accelerated detector is related to the Unruh effect. $C$ and $X$ are nonlocal: they record correlations between the two detectors that are established through the field. The coherence $X$, in particular, describes the creation of an excitation in both detectors at once, and it is the term that carries the harvested entanglement.

\paragraph{Quantifying entanglement.}
We measure entanglement with the negativity~\cite{ZyczkowskiEtAl1998, VidalWerner2002},
\begin{equation}\label{eq:negativity_def}
    \mathcal{N}(\hat{\rho}) \equiv \frac{||\hat{\rho}^{T_B}||_1 -1}{2},
\end{equation}
where $\hat{\rho}^{T_B}$ is the partial transpose of $\hat{\rho}$ with respect to $B$ and $||\hat{\rho}||_{1}=\text{Tr}\sqrt{\hat{\rho}^\dagger\hat{\rho}}$ is the trace norm. A two-qubit state is entangled if and only if its partial transpose has a negative eigenvalue~\cite{Peres1996, Horodecki1996}, and the negativity measures the size of that eigenvalue. For the state~\eqref{eq:final_state} one finds, to leading order,
\begin{align}\label{negativityA}
    \mathcal{N}(\hat{\rho}_{AB})&=\max\left[0,\sqrt{|X|^2+\frac{(P_A-P_B)^2}{4}}\right.\nonumber\\
    &\qquad\left.-\frac{P_A+P_B}{2}\right]+\mathcal{O}(\lambda^4).
\end{align}
For identical detectors moving symmetrically, $P_A=P_B=P$, and this reduces to
\begin{equation}\label{negativityB}
    \mathcal{N}(\hat{\rho}_{AB}) = \max\left[0, |X| -P \right]+\mathcal{O}(\lambda^4).
\end{equation}
This formula summarises the physics of harvesting: the detectors become entangled only if the nonlocal coherence $|X|$ wins over the local noise $P$. The coherence $C$ does not enter, because it sits in the other block of the partial transpose. Nor does the fourth-order population $\bra{11}\hat{\rho}_{AB}\ket{11}$, which is needed only when the second-order result vanishes identically~\cite{Smith2017}.

\section{A minimal length from a curved momentum space}
\label{sec:Modified-Wightman-Function}

Following Davies and Tee~\cite{DaviesTee2024}, we introduce the minimal length through the modified dispersion relation
\begin{equation}\label{eq:modified_dispersion}
    \mathcal{E}(p)^2= p^2 +\kappa\eta^2p^4+m^2,
\end{equation}
where $\eta$ is a minimal length scale and $\kappa$ is a dimensionless constant that sets the strength and sign of the deformation. We only need the massless case, $m=0$. The group velocity, $d\mathcal{E}/dp\simeq1+\tfrac{3}{2}\kappa\eta^2p^2$, shows that short-wavelength modes travel faster than light for $\kappa>0$ and slower than light for $\kappa<0$. Quartic corrections of this kind arise in some realisations of doubly special relativity~\cite{AmelinoCamelia2000}, in Ho\v{r}ava--Lifshitz gravity~\cite{Horava2009} and in field theories built on generalised uncertainty principles~\cite{TodorinovBossoDas2018}.

On its own, Eq.~\eqref{eq:modified_dispersion} would single out a preferred frame. The way out, common to doubly special relativity and relative locality~\cite{AmelinoCameliaFreidel2011}, is to regard momentum space as curved. In flat momentum space the mass shell $p_\mu\eta^{\mu\nu} p_\nu=m^2$ is simply the set of momenta at distance $m$ from the origin. On a curved momentum space it becomes the set of momenta at geodesic distance $m$ from the origin~\cite{Amelino-Camelia2011},
\begin{equation}\label{eq:dispersion_modification}
    D(0,p^\mu) = \int_0^1ds\,\sqrt{g_{\mu\nu}\dot{p}^\mu\dot{p}^\nu} = m,
\end{equation}
where the integral runs along the geodesic from the origin to $p^\mu$, parametrised by $s$. Davies and Tee choose the momentum-space metric $g_{\mu\nu}$ so that Eq.~\eqref{eq:dispersion_modification} reproduces Eq.~\eqref{eq:modified_dispersion}, and build the two-point function of the field with the corresponding dispersion relation and invariant momentum measure~\cite{DaviesTee2024}. To first order in $\kappa\eta^2$, the Wightman function is
\begin{equation}\label{eq:modified_Wightman}
    W\left(\mathbf{x},\mathbf{x}'\right) = -\frac{1}{4\pi^2\sigma_\epsilon^2}\left(1-\frac{\kappa\eta^2}{\sigma_\epsilon^2} \right),
\end{equation}
where $\sigma_\epsilon^2=(\Delta t-i\epsilon)^2-|\Delta\mathbf{x}|^2$ and $\epsilon\to0^+$ fixes the singular structure on the light cone. The first term is the familiar massless Wightman function. The correction is suppressed by $\kappa\eta^2/\sigma^2$, so it is negligible at macroscopic separations, but it is more singular on the light cone; we treat both terms as distributions defined by the $i\epsilon$ prescription (Appendix~\ref{app:P}). Crucially, $W$ still depends only on the invariant interval. As we shall see, this is why the deformation preserves the thermal character of the Unruh effect, in agreement with Ref.~\cite{DaviesTee2024}.

\section{Results}
\label{sec:Results}

\subsection{Detector trajectories}

\begin{figure}[h]
    \centering
    \includegraphics[width=0.9\linewidth]{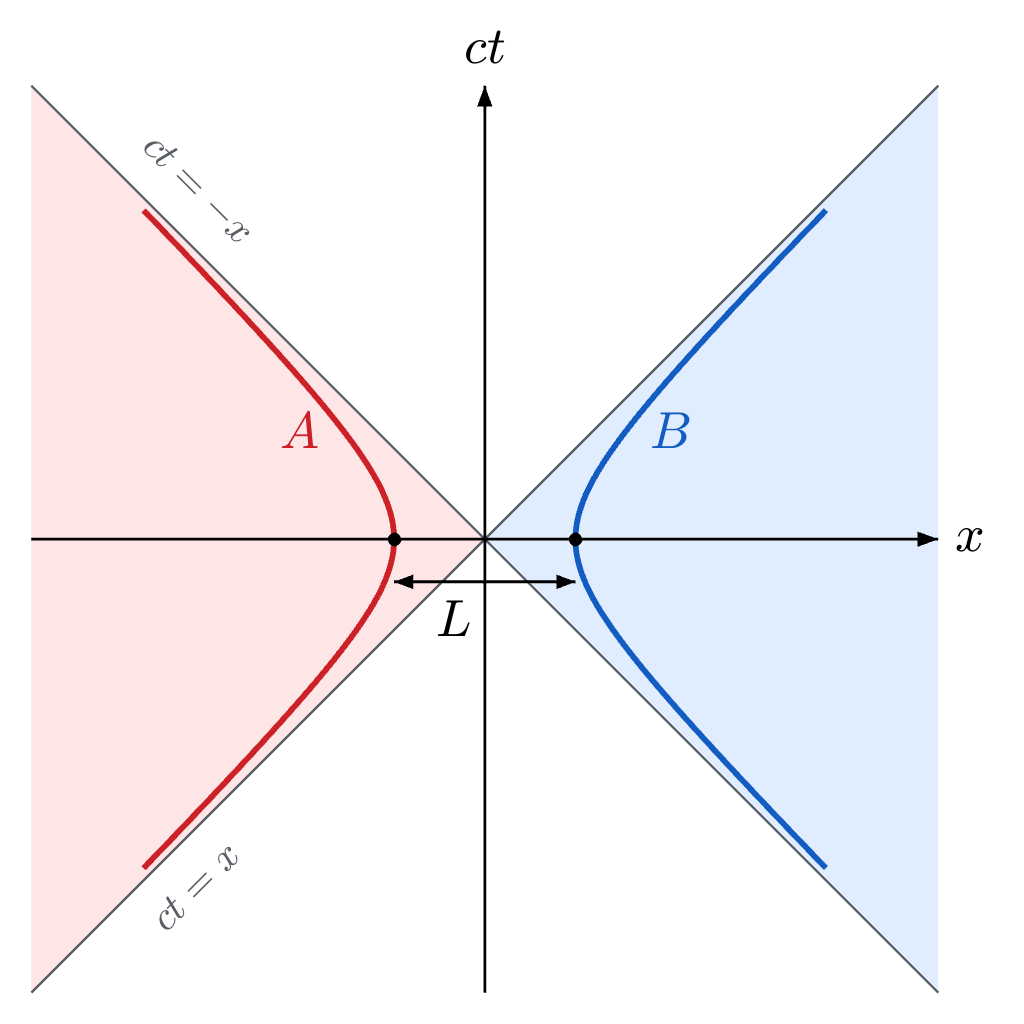}
    \caption{Minkowski diagram of the two worldlines. Alice ($A$) and Bob ($B$) accelerate uniformly in opposite directions with proper acceleration $a=2/L$, where $L$ is their distance of closest approach. Their worldlines are confined to the left (red) and right (blue) Rindler wedges, which are causally disconnected.}\label{fig:Trajectories}
\end{figure}

Alice and Bob accelerate uniformly in opposite directions along the worldlines
\begin{align}
     x_A &= -\frac{L}{2}\cosh\left(\frac{2\tau_A}{L}\right),   &t_A = \frac{L}{2}\sinh\left(\frac{2\tau_A}{L}\right),\\
     x_B &= \frac{L}{2}\cosh\left(\frac{2\tau_B}{L}\right),    &t_B = \frac{L}{2}\sinh\left(\frac{2\tau_B}{L}\right).
\end{align}
Both have proper acceleration $a=2/L$, where $L$ is their distance of closest approach at $t=0$. Changing $L$ therefore changes the separation and the acceleration together. The two hyperbolae lie in opposite Rindler wedges (Fig.~\ref{fig:Trajectories}), and every point of Alice's worldline is spacelike separated from every point of Bob's. Since the Wightman function~\eqref{eq:modified_Wightman} depends only on $\sigma^2$, $W(\mathbf{x}_A,\mathbf{x}_B)=W(\mathbf{x}_B,\mathbf{x}_A)$ is real, and the field commutator vanishes between the two worldlines. The detectors cannot communicate through the field, and any entanglement acquired constitutes genuine entanglement harvesting~\cite{TjoaMartinMartinez2021}. Without deformation, antiparallel acceleration is known to enhance harvesting with respect to inertial motion in parts of the parameter space~\cite{Salton2015}, although acceleration can also suppress it elsewhere~\cite{Liu2022}.

Taken individually, each detector perceives the Minkowski vacuum as a thermal bath at the Unruh temperature $a/2\pi$~\cite{Fulling1973, Davies1975, Unruh1976, Crispino2008}. This is the origin of the local noise $P$, and it is the effect whose modification by the minimal length was studied in Refs.~\cite{DaviesTee2023, DaviesTee2024}.

It is convenient to introduce the dimensionless parameters
\begin{align}
    E = \Omega T, \qquad D = \frac{L}{T}=\frac{2}{aT}, \qquad \alpha =\frac{\kappa\eta^2}{T^2}.
\end{align}
$E$ measures the gap in units of the inverse interaction time, $D$ measures the inverse acceleration in the same units, and $\alpha$ measures the deformation on the scale of the switching time. Scans in $E$ at fixed $D$ and $\alpha$ correspond to varying $\Omega$ at fixed $T$, $L$ and $\kappa\eta^2$.

\subsection{Structure of the matrix elements}

The integrals for $P$ and $X$ can be reduced to a single quadrature (Appendices~\ref{app:P} and \ref{app:X}). We find
\begin{align}
    \frac{P}{\lambda^2} &= \frac{1}{4\pi}\integrale dq\; H_\alpha(q)\,\frac{q}{e^{\pi D q}-1}\,e^{-(E-q)^2/2}, \label{eq:P_main}\\
    \frac{X}{\lambda^2} &= -\frac{1}{8\pi}\integrale dq\; H_\alpha(q)\,\frac{q}{\sinh(\pi D q/2)}\,e^{-(E-q)^2/2}, \label{eq:X_main}
\end{align}
with
\begin{equation}\label{eq:H_main}
    H_\alpha(q)=1+\frac{\alpha}{6}\left(q^2+\frac{4}{D^2}\right).
\end{equation}
Each factor in these formulas has a clear physical meaning. The Gaussian $e^{-(E-q)^2/2}$ comes from the switching function: a detector that interacts with the field for a finite time $T$ is sensitive only to frequencies $q$ within about one unit of its dimensionless gap $E$. Since $\pi D=2\pi/(aT)$, the factor $q/(e^{\pi Dq}-1)$ in Eq.~\eqref{eq:P_main} is the Planck distribution at the Unruh temperature $a/2\pi$, expressed in units of $1/T$, while $q/\sinh(\pi Dq/2)$ in Eq.~\eqref{eq:X_main} describes the vacuum correlations between the two Rindler wedges. In both cases $q$ is conjugate to the boost (Rindler) time that separates the two events: the difference of proper times for $P$, and their sum for $X$, because Bob's proper time runs against the boost time in the left wedge.

The entire effect of the minimal length is contained in the factor $H_\alpha$, which is the same for $P$ and $X$ and leaves the Planck factor untouched. The deformation therefore does not alter the thermal character of the Unruh effect: it multiplies every frequency component by the same amount, for both the local noise and the nonlocal correlations. The $q^2$ term in Eq.~\eqref{eq:H_main} is the ultraviolet enhancement ($\alpha>0$) or suppression ($\alpha<0$) expected from the $p^4$ term in the dispersion relation. The term $4/D^2=(aT)^2$ shows that, along an accelerated worldline, the acceleration is itself one of the scales probed by the deformation. Equation~\eqref{eq:H_main} also makes the validity of the linear approximation explicit. We need $|H_\alpha-1|\ll1$ over the frequencies sampled by the detectors, $|q-E|\lesssim1$, that is, $|\alpha|(E^2+1+4/D^2)\ll1$. In other words, the gap, the inverse interaction time and the acceleration must all be small compared with the inverse deformation scale $1/(\sqrt{|\kappa|}\,\eta)$.

The competition between $|X|$ and $P$ that decides harvesting follows from Eqs.~\eqref{eq:P_main} and~\eqref{eq:X_main}. Wherever $X\leq0$, which is always the case for $\alpha\geq0$, we find (Appendix~\ref{app:X})
\begin{align}\label{eq:margin_main}
    \frac{|X|-P}{\lambda^2}&=\frac{e^{-E^2/2}}{4\pi}\int_0^\infty dq\,q\,e^{-q^2/2}H_\alpha(q)\nonumber\\
    &\quad\times\frac{\sinh[(E-\pi D/4)q]}{\cosh(\pi Dq/4)}.
\end{align}
The above formula lead to the following three consequences:

(i) \textit{The harvesting threshold does not move.} For $\alpha\geq0$, $H_\alpha>0$ and the integrand has the sign of $E-\pi D/4$. Entanglement is therefore harvested if and only if
\begin{equation}\label{eq:threshold}
    E>\frac{\pi D}{4}\qquad\Longleftrightarrow\qquad \Omega a T^2>\frac{\pi}{2},
\end{equation}
whatever the value of $\alpha$. For $\alpha<0$ the integrand still vanishes identically at $E=\pi D/4$, so the threshold remains a zero of the negativity. The minimal length can change how much entanglement is harvested, but not whether it is harvested, because it multiplies each frequency component of both competing terms by the same factor $H_\alpha$.

(ii) \textit{The sign of $\kappa$ decides the trend.} The first-order change of Eq.~\eqref{eq:margin_main} is $\alpha$ times an integral with the sign of $E-\pi D/4$. Throughout the harvesting region, superluminal deformations ($\alpha>0$) therefore increase the negativity and subluminal ones ($\alpha<0$) decrease it. Physically, the nonlocal term is carried by higher frequencies than the local one: for large gaps, $|X|$ is dominated by $q\simeq E-\pi D/2$ and $P$ by $q\simeq E-\pi D$. Since $H_\alpha$ grows with frequency for $\alpha>0$ and decreases for $\alpha<0$, the deformation favours $X$ in the first case and penalises it in the second.

(iii) \textit{Harvesting survives at large gaps.} For $E\gg1$, the local noise falls off as $P\propto e^{-2\pi\Omega/a}$, the Boltzmann factor at the Unruh temperature, whereas $|X|\propto e^{-\pi\Omega/a}$. The noise dies out much faster than the correlations, so the negativity remains positive, although small, at arbitrarily large gaps.

\subsection{Numerical results}

\begin{figure}[h]
    \centering
    \includegraphics[width=1\linewidth]{ 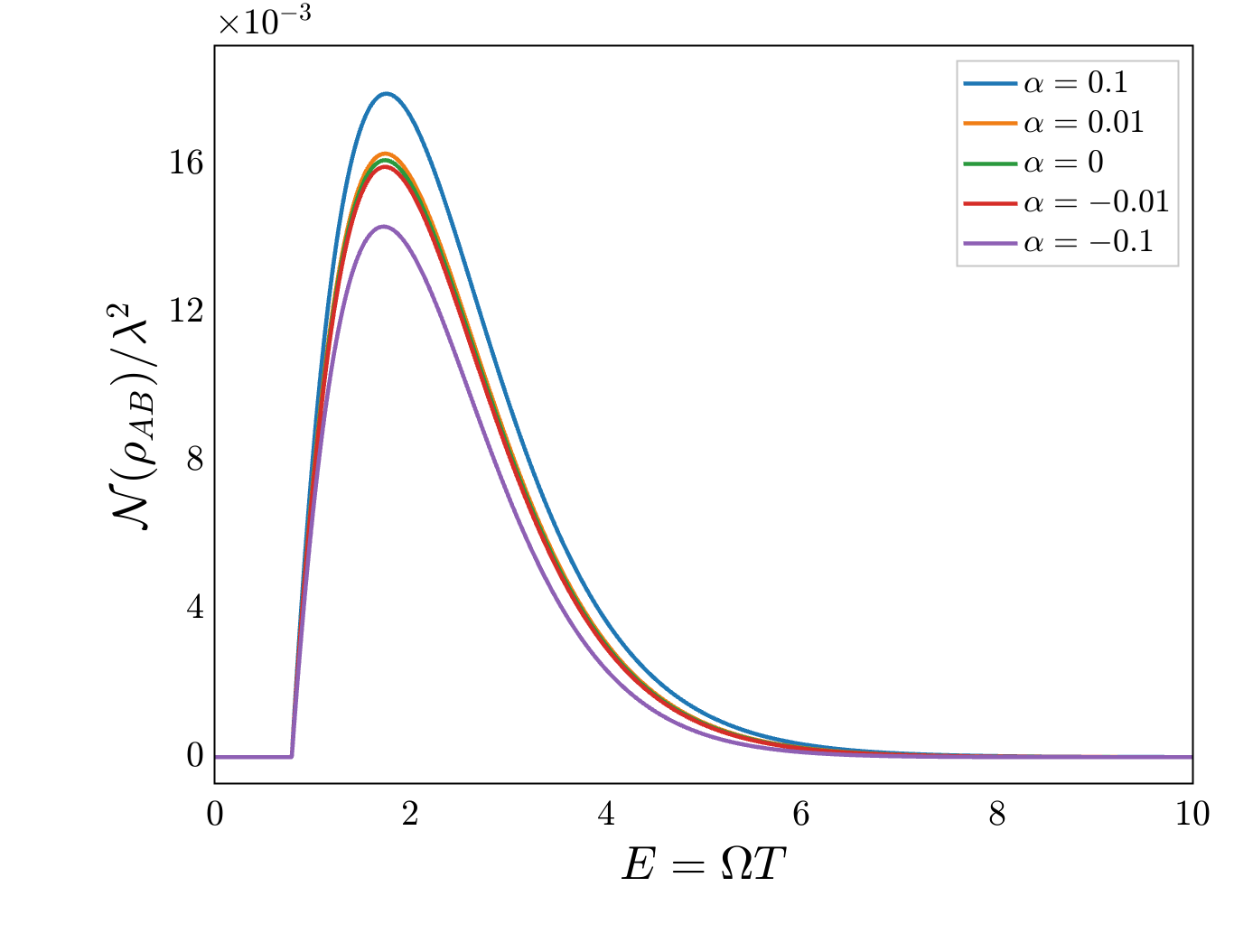}
    \caption{Negativity $\mathcal{N}(\rho_{AB})/\lambda^2$ as a function of $E=\Omega T$ for $D=1$ and $\alpha\in\{\pm0.1,\pm0.01,0\}$. The onset of harvesting at $E=\pi/4$ is the same for all $\alpha$; the deformation changes the height of the maximum and shifts it only slightly.}
    \label{fig:negativity}
\end{figure}

\paragraph{Negativity.}
Figure~\ref{fig:negativity} shows the negativity as a function of $E$ for $D=1$, i.e. $aT=2$. Below $E=\pi/4\approx0.79$ no entanglement is harvested, for every value of $\alpha$, as predicted by Eq.~\eqref{eq:threshold}. Above the threshold the negativity rises steeply, peaks at $E\approx1.74$ and then decays slowly, because the local noise dies out faster than the nonlocal coherence. The deformation leaves the threshold where it is, but rescales the curve: for $\alpha=\pm0.1$ the maximum changes by about $\pm11\%$, while its position moves only slightly, from $E\approx1.73$ for $\alpha=-0.1$ to $E\approx1.75$ for $\alpha=0.1$. The sharp onset of harvesting at a critical gap is the entanglement ``sudden death'' in parameter space already noted for antiparallel detectors in Ref.~\cite{Salton2015}; here it acquires the simple closed form~\eqref{eq:threshold}.

\begin{figure}[h]
    \centering
    \includegraphics[width=1.2\linewidth]{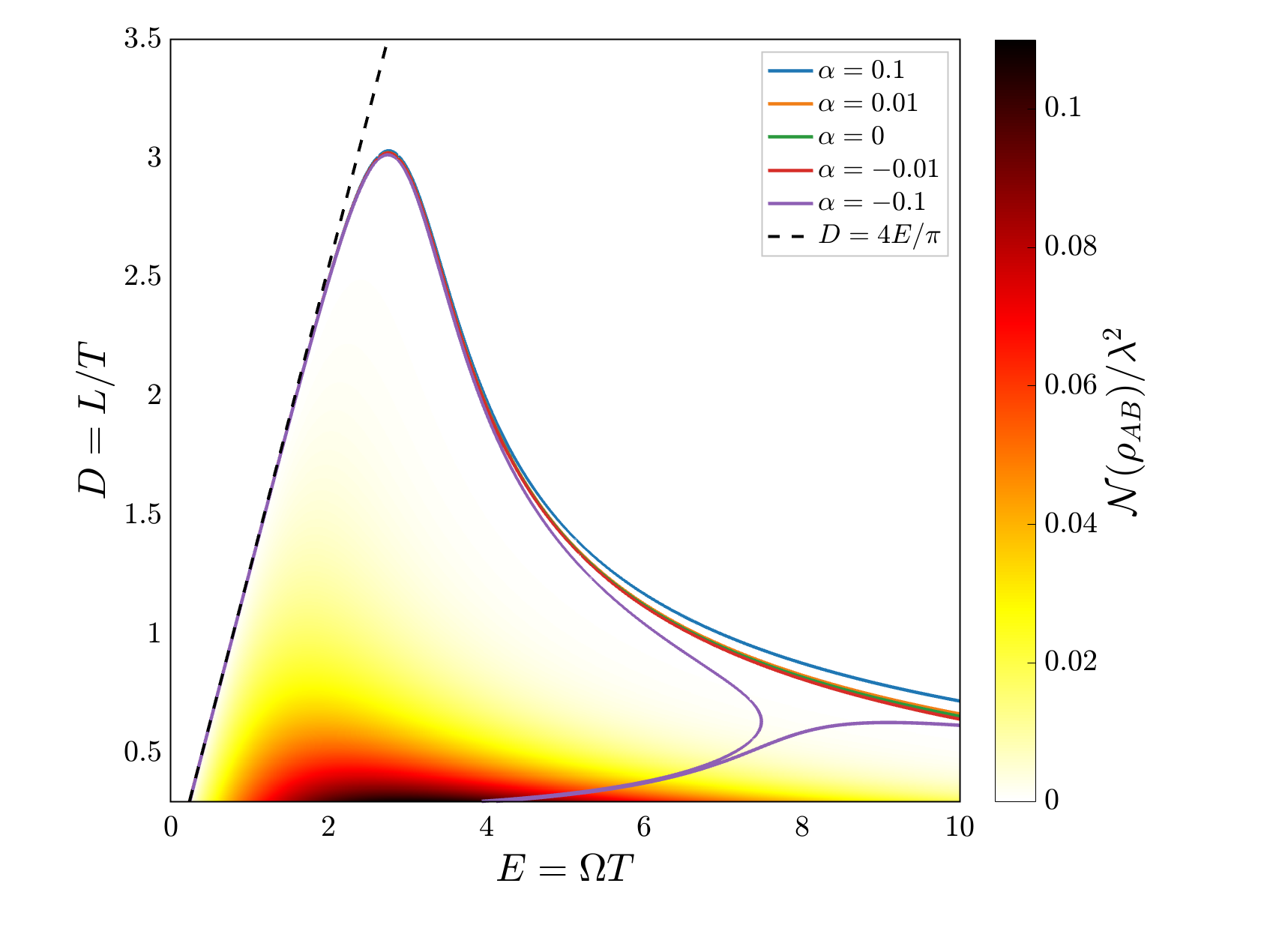}
    \caption{Negativity $\mathcal{N}(\rho_{AB})/\lambda^2$ for $\alpha=0$ as a function of $E=\Omega T$ and $D=L/T$. Solid curves are the contours $\mathcal{N}/\lambda^2=10^{-4}$ for the values of $\alpha$ used in Fig.~\ref{fig:negativity}. The black dashed line is the exact harvesting threshold $E=\pi D/4$, derived for $\alpha\geq0$ in Appendix~\ref{app:X}.}
    \label{fig:heatmap}
\end{figure}

Figure~\ref{fig:heatmap} extends this picture to the $(E,D)$ plane. The colour map shows the undeformed negativity, and the dashed line marks the exact threshold $E=\pi D/4$. The solid curves enclose the regions where $\mathcal{N}/\lambda^2>10^{-4}$, i.e. where harvesting is appreciable rather than merely nonzero. These contours move outwards for $\alpha>0$ and inwards for $\alpha<0$. This reflects the change in the amount of harvested entanglement, not a change of the region where harvesting is possible, which for $\alpha\geq0$ is fixed by Eq.~\eqref{eq:threshold}. Harvesting is strongest at small $D$, where the detectors are close to each other at closest approach and strongly accelerated.

\begin{figure}[h]
    \centering
    \includegraphics[width=1\linewidth]{ 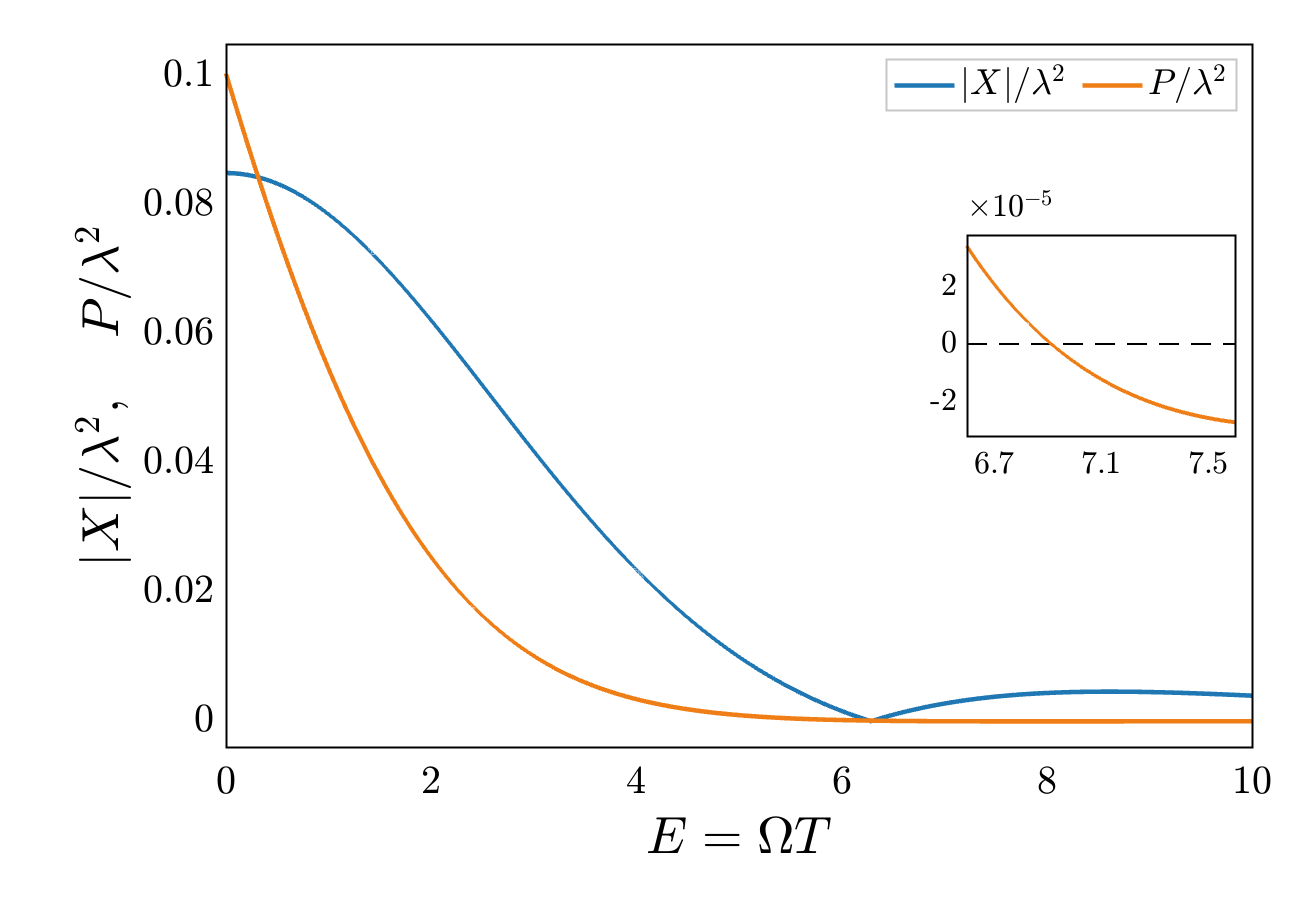}
    \caption{Local noise $P/\lambda^2$ and nonlocal coherence $|X|/\lambda^2$ as functions of $E=\Omega T$ for $D=0.4$ and $\alpha=-0.1$. $X$ changes sign at $E\approx6.3$, producing the dip in $|X|$ that separates the two harvesting regions, and $P$ becomes negative for $E\gtrsim6.9$ (see inset). Both features occur where the first-order correction is as large as the undeformed term, outside the validity of the linear approximation.}
    \label{fig:competition}
\end{figure}

For the most negative deformation, $\alpha=-0.1$, the contour develops a detached island at small $D$ and large $E$. Figure~\ref{fig:competition} shows where this island comes from, for $D=0.4$. The nonlocal coherence $X$ changes sign at $E\approx6.3$, so $|X|$ dips to zero and briefly falls below $P$ before growing again. This behaviour, however, lies outside the domain of validity of the linearised theory. For $D=0.4$ ($aT=5$), the acceleration alone already gives $|H_\alpha-1|\approx0.42$ at zero frequency. $X$ can vanish only where the first-order correction cancels the undeformed term completely, which happens for $|\alpha|(E^2+4/D^2)/6\approx 1$. Shortly afterwards, at $E\approx6.9$, the excitation probability $P$ itself becomes negative (see inset in Fig.~\ref{fig:competition}). The appearance of the island should therefore be read as a signal that the deformation must be treated nonperturbatively in this regime, rather than as a robust prediction.

\begin{figure}[h]
    \centering
    \includegraphics[width=1\linewidth]{ 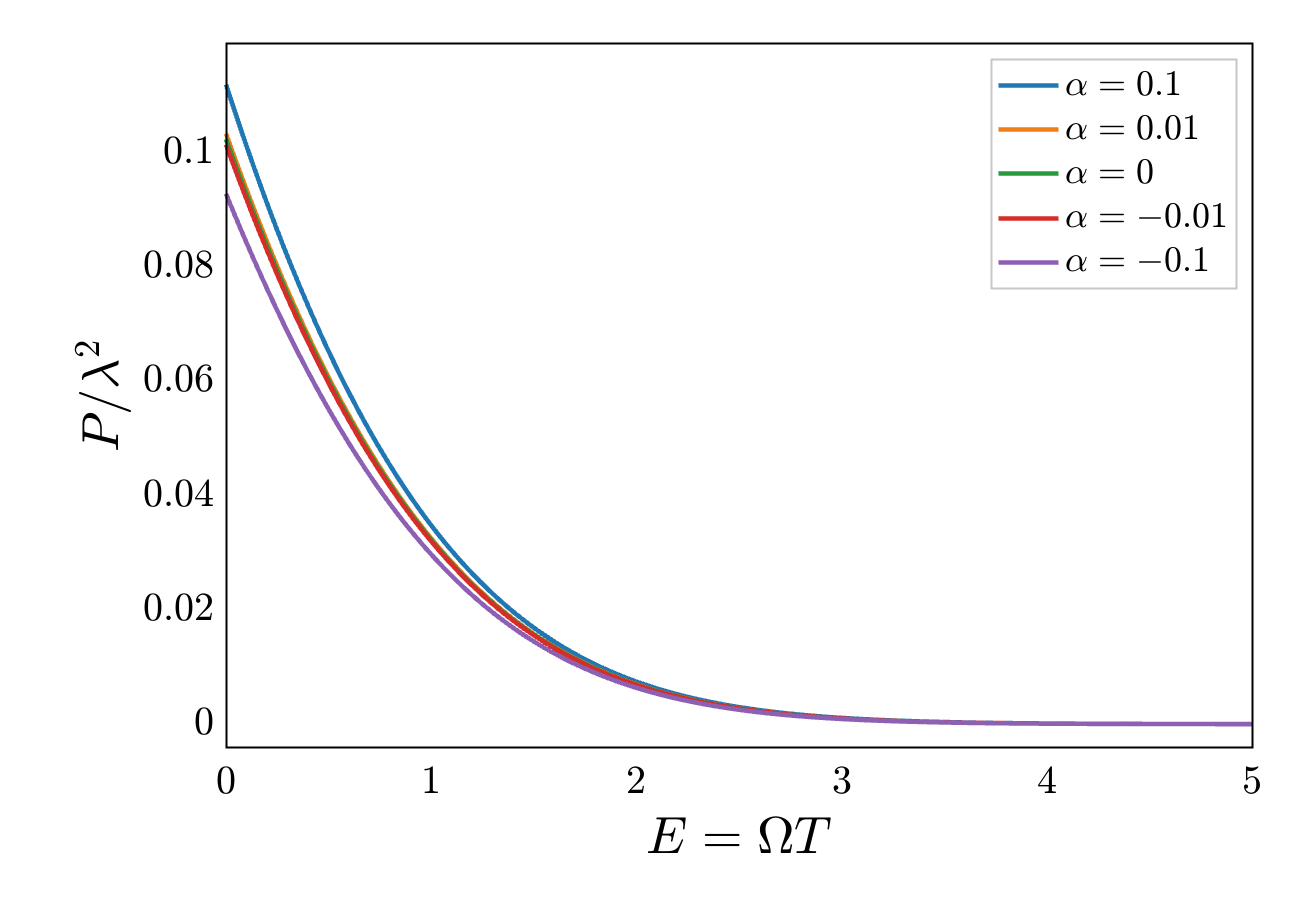}
    \caption{Local excitation probability $P/\lambda^2$ as a function of $E=\Omega T$ for $D=1$ and the values of $\alpha$ used in Fig.~\ref{fig:negativity}.}
    \label{fig:P}
\end{figure}

\begin{figure}[h]
    \centering
    \includegraphics[width=1\linewidth]{ 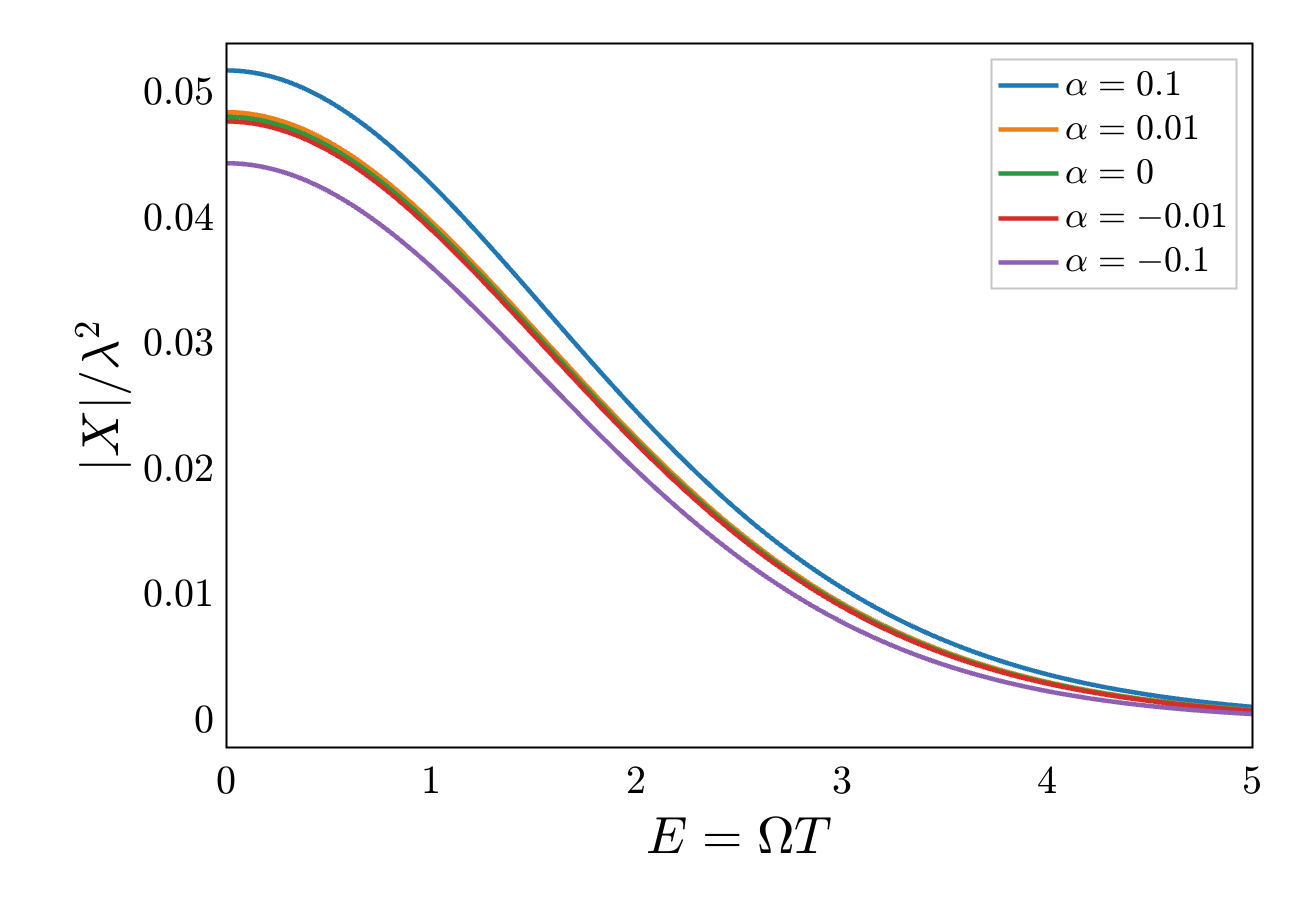}
    \caption{Nonlocal coherence $|X|/\lambda^2$ as a function of $E=\Omega T$ for $D=1$ and the values of $\alpha$ used in Fig.~\ref{fig:negativity}.}
    \label{fig:X}
\end{figure}

\paragraph{Local noise and nonlocal coherence.}
Figures~\ref{fig:P} and \ref{fig:X} show the magnitude of the two competing terms separately for $D=1$. The local noise drops rapidly with the gap, from $P/\lambda^2\approx0.10$ at $E=0$ to about $10^{-4}$ at $E=4$. The coherence $|X|$ is largest at $E=0$, where the integrand of Eq.~\eqref{eq:X_main} is sampled symmetrically, and decays more slowly, reaching $|X|/\lambda^2\approx3\times10^{-3}$ at $E=4$. In both cases a positive (negative) $\alpha$ raises (lowers) the curve. The absolute shifts are largest at small $E$, where $P$ and $|X|$ are themselves largest. The relative shifts, instead, grow with $E$, because the factor $H_\alpha$ in Eq.~\eqref{eq:H_main} grows with the frequencies being sampled. For $\alpha=0.1$, for example, the relative increase of $|X|$ grows from $8\%$ at $E=0$ to $21\%$ at $E=4$, whereas that of $P$ stays between $8\%$ and $12\%$. This is the frequency argument of point (ii) at work.

\section{Conclusion}
\label{sec:Conclusion}

In conclusion, we have studied how a minimum observable length, implemented through a quartic modification of the dispersion relation on a curved momentum space, affects the entanglement that two antiparallel accelerated Unruh--DeWitt detectors can harvest from the vacuum of a massless scalar field. To first order in the deformation, the problem has a simple structure. The minimal length enters only through the factor $H_\alpha$ of Eq.~\eqref{eq:H_main}, quadratic in both frequency and acceleration, which multiplies each frequency component of the local noise and of the nonlocal correlations and leaves the Planck factor of the Unruh effect intact.

We have demonstrated analytically and numerically the following results. First, the boundary of the harvesting region, $\Omega aT^2=\pi/2$, is insensitive to the minimal length. Second, superluminal deformations ($\kappa>0$) increase the harvested entanglement and subluminal ones ($\kappa<0$) decrease it, because the nonlocal correlations are carried by higher frequencies than the local noise. Third, the fragmentation of the harvesting region that the linearised theory predicts for strongly subluminal deformations appears only where the first-order correction is as large as the undeformed term. It marks the limit of the perturbative description rather than a new physical regime.

Several directions remain open. A nonperturbative treatment of the deformed Wightman function would settle the fate of the harvesting islands observed in this work. Other trajectories, such as parallel, inertial or circular motion, would show whether the deformation always acts identically on local and nonlocal terms, which is what protects the harvesting threshold here. Finally, it would be interesting to compare these results with bandlimited models of the minimal length~\cite{HendersonMenicucci2020, FunaiMenicucci2024}, in which the dispersion relation is left unchanged and the minimal length instead affects the locality of the interaction between detectors and field. Bandlimitation is itself closely related to generalised uncertainty principles through sampling theory, and this connection can be made Lorentz covariant~\cite{Pye2023}.

\acknowledgements
The authors acknowledge useful discussions with Dr Simon Milz and Prof Erika Andersson (Heriot-Watt University, Edinburgh, UK).

\onecolumngrid

\clearpage
\appendix

\section{\texorpdfstring{Calculation of the matrix element $P$}{Calculation of the matrix element P}}
\label{app:P}

For the trajectories of Sec.~\ref{sec:Results}, symmetry gives $P_A=P_B=P$.
We calculate $P$ and $X$ to order $\lambda^2$, keeping the correction linear in $\alpha$.
We use $E=\Omega T$, $D=L/T>0$, $\alpha=\kappa\eta^2/T^2$ and $b=\pi D/2$.
With $u=(\tau+\tau')/T$ and $v=(\tau-\tau')/T$, the Gaussian switching functions give
\[
    d\tau\,d\tau'\,\chi(\tau)\chi(\tau')
    =\frac{T^2}{2}\,du\,dv\,e^{-(u^2+v^2)/2}.
\]

For two points on the same trajectory, $\sigma^2=L^2\sinh^2(v/D)$. At finite $\epsilon$ the interval in Eq.~\eqref{eq:modified_Wightman} factorises as
\[
    \frac{\sigma_\epsilon^2}{L^2}
    =\left[\sinh(v/D)-i\frac{\epsilon}{L}e^{u/D}\right]
     \left[\sinh(v/D)-i\frac{\epsilon}{L}e^{-u/D}\right].
\]
Both factors approach $\sinh(v/D)$ from the lower half of the complex plane. Since $\sinh(v/D)$ is increasing, the limiting prescription is $v\to v-i0^+$ for every $u$. We represent this boundary value with a dimensionless regulator $0<\delta<b$. The Gaussian integral over $u$ then gives
\eq{eq:P_time}{
    \frac{P}{\lambda^2}
    =-\frac{\sqrt{\pi/2}}{4\pi^2D^2}\lim_{\delta\to0^+}
      \integrale dv\,e^{-v^2/2-iEv}
      \left[f_\delta(v)-\frac{\alpha}{D^2}f_\delta^2(v)\right],
    \qquad f_\delta(v)=\frac{1}{\sinh^2[(v-i\delta)/D]}.
}

With the convention $\tilde f(q)=\integrale dv\,e^{-iqv}f(v)$, Fourier inversion and the Gaussian integral give
\eq{eq:gaussian_fourier}{
    \integrale dv\,e^{-v^2/2-iEv}f(v)
    =\frac{1}{\sqrt{2\pi}}\integrale dq\,e^{-(E-q)^2/2}\tilde f(q).
}
Only the transform of $f_\delta$ is needed. Combining the identity $D^2f_\delta''=4f_\delta+6f_\delta^2$ with $\widetilde{f_\delta''}=-q^2\tilde f_\delta$ gives
\eq{eq:H_alpha}{
    \mathcal{F}\!\left[f_\delta-\frac{\alpha}{D^2}f_\delta^2\right](q)
    =H_\alpha(q)\tilde f_\delta(q),\qquad
    H_\alpha(q)=1+\frac{\alpha}{6}\left(q^2+\frac{4}{D^2}\right).
}
This is the origin of the factor $H_\alpha$ in Eq.~\eqref{eq:H_main}: the $1/\sigma^4$ correction in Eq.~\eqref{eq:modified_Wightman} is, along the trajectory, a combination of the undeformed term and its second derivative.

Putting $x=v/D$ and $\varepsilon=\delta/D$ gives $\tilde f_\delta(q)=D\tilde h_\varepsilon(Dq)$, where
\[
    \tilde h_\varepsilon(q)=\integrale dx\,\frac{e^{-iqx}}{\sinh^2(x-i\varepsilon)}.
\]
The integrand has double poles at $z_n=i(n\pi+\varepsilon)$, $n\in\mathbb Z$. Since $\sinh(w+in\pi)=(-1)^n\sinh w$, its Laurent expansion about $z_n$ is
\[
    \frac{e^{-iq(z_n+w)}}{\sinh^2(z_n+w-i\varepsilon)}
    =e^{(n\pi+\varepsilon)q}\left(\frac{1}{w^2}-\frac{iq}{w}+\mathcal O(1)\right).
\]
The residue is therefore $-iq\,e^{(n\pi+\varepsilon)q}$. For $q>0$ we close the contour clockwise in the lower half-plane, enclosing $n=-1,-2,\ldots$; for $q<0$ we close it anticlockwise in the upper half-plane, now including $n=0$. Summing the residues gives
\[
    \tilde h_\varepsilon(q)=
    \begin{cases}
      -2\pi i\,(-iq)e^{\varepsilon q}\displaystyle\sum_{n=1}^{\infty}e^{-n\pi q}, & q>0,\\[4pt]
      \phantom{-}2\pi i\,(-iq)e^{\varepsilon q}\displaystyle\sum_{n=0}^{\infty}e^{n\pi q}, & q<0
    \end{cases}
    =-\frac{2\pi q\,e^{\varepsilon q}}{e^{\pi q}-1}.
\]
Thus $\tilde h(q)=\lim_{\varepsilon\to0^+}\tilde h_\varepsilon(q)=-\pi q\,e^{-\pi q/2}/\sinh(\pi q/2)$. Restoring the scale $D$, we obtain
\eq{eq:Fourier1}{
    \tilde f_\delta(q)=-\frac{2\pi D^2q\,e^{\delta q}}{e^{2bq}-1}
    \quad\xrightarrow{\ \delta\to0^+\ }\quad
    -\frac{2\pi D^2q}{e^{2bq}-1},\qquad \tilde f_\delta(0)=-2D.
}

The Gaussian in Eq.~\eqref{eq:gaussian_fourier} allows us to take the limit inside the integral.
Substituting into Eq.~\eqref{eq:P_time} and pairing $q$ with $-q$ gives
\begin{align}
    \frac{P}{\lambda^2}
    &=\frac{1}{4\pi}\integrale dq\,q\,H_\alpha(q)\,
      \frac{e^{-(E-q)^2/2}}{e^{2bq}-1} \nonumber\\
    &=\frac{e^{-E^2/2}}{4\pi}\int_0^\infty dq\,q\,e^{-q^2/2}H_\alpha(q)\,
      \frac{\cosh[(E-b)q]}{\sinh(bq)} ,
    \label{eq:P_fourier}
\end{align}
which is Eq.~\eqref{eq:P_main} of the main text. In the inertial limit $D\to\infty$ with $\alpha=0$, Eq.~\eqref{eq:P_fourier} reduces to the familiar result $P/\lambda^2=[e^{-E^2/2}-\sqrt{\pi/2}\,E\,\mathrm{erfc}(E/\sqrt2)]/4\pi$ for Gaussian switching~\cite{PozasKerstjensMartinMartinez2015}.

\clearpage

\section{\texorpdfstring{Calculation of the matrix element $X$}{Calculation of the matrix element X}}
\label{app:X}

For points on opposite trajectories, the interval depends only on the sum of the proper times,
\[
    \sigma_{AB}^2=-L^2\cosh^2\!\left(\frac{\tau_A+\tau_B}{L}\right)
                 =-L^2\cosh^2(u/D)<0,
\]
where now $u=(\tau_A+\tau_B)/T$ and $v=(\tau_A-\tau_B)/T$.
Since $|\sigma_\epsilon^2|\geq L^2$, we can take $\epsilon\to0^+$ directly. The Wightman function is real and symmetric, so the two step functions in $X$ add up to one. Writing $g(u)=1/\cosh^2(u/D)$, we obtain
\[
    W_{AB}=\frac{1}{4\pi^2L^2}\left[g(u)+\frac{\alpha}{D^2}g^2(u)\right].
\]
The phase is now $e^{-iEu}$, and the Gaussian integral over $v$ gives
\eq{eq:X_time}{
    \frac{X}{\lambda^2}
    =-\frac{\sqrt{\pi/2}}{4\pi^2D^2}\integrale du\,e^{-u^2/2-iEu}
      \left[g(u)+\frac{\alpha}{D^2}g^2(u)\right].
}
The sine part integrates to zero because $g$ is even, so $X$ is real.

The identity $D^2g''=4g-6g^2$ gives the same factor $H_\alpha(q)$ as in Eq.~\eqref{eq:H_alpha}:
\eq{eq:K_fourier}{
    \mathcal{F}\!\left[g+\frac{\alpha}{D^2}g^2\right](q)=H_\alpha(q)\tilde g(q).
}
To obtain $\tilde g(q)$ from Eq.~\eqref{eq:Fourier1}, we use the double-angle identity
\[
    \frac{1}{\cosh^2 z}=\frac{1}{\sinh^2 z}-\frac{4}{\sinh^2(2z)}.
\]
Setting $z=(u-i\delta)/D$ with $0<\delta<b/2$ gives
$g(u-i\delta)=f_\delta(u)-4f_{2\delta}(2u)$.
Since $|g(u-i\delta)|=[\cosh^2(u/D)-\sin^2(\delta/D)]^{-1}\leq 2g(u)$, we can take the limit under the Fourier integral.
Using the scaling rule $\mathcal{F}[f(2u)](q)=\tilde f(q/2)/2$, we find
\[
    \tilde g(q)=\lim_{\delta\to0^+}\left[\tilde f_\delta(q)-2\tilde f_{2\delta}(q/2)\right]
    =2\pi D^2q\left[\frac{1}{e^{bq}-1}-\frac{1}{e^{2bq}-1}\right].
\]
Simplifying, and extending by continuity to $q=0$, gives
\eq{eq:g_fourier}{
    \tilde g(q)=\frac{\pi D^2q}{\sinh(bq)},\qquad \tilde g(0)=2D.
}

Applying Eq.~\eqref{eq:gaussian_fourier} to Eq.~\eqref{eq:X_time} and pairing $q$ with $-q$, we find
\begin{align}
    \frac{X}{\lambda^2}
    &=-\frac{1}{8\pi}\integrale dq\,q\,H_\alpha(q)\,
      \frac{e^{-(E-q)^2/2}}{\sinh(bq)} \nonumber\\
    &=-\frac{e^{-E^2/2}}{4\pi}\int_0^\infty dq\,q\,e^{-q^2/2}H_\alpha(q)\,
      \frac{\cosh(Eq)}{\sinh(bq)} ,
    \label{eq:X_fourier}
\end{align}
which is Eq.~\eqref{eq:X_main} of the main text.

For $\alpha\geq0$, $H_\alpha(q)>0$ and Eqs.~\eqref{eq:P_fourier} and \eqref{eq:X_fourier} give $P>0$ and $X<0$.
Using $\cosh(Eq)-\cosh[(E-b)q]=2\sinh[(E-b/2)q]\sinh(bq/2)$, we obtain
\eq{eq:harvesting_margin}{
    \frac{|X|-P}{\lambda^2}
    =\frac{e^{-E^2/2}}{4\pi}\int_0^\infty dq\,q\,e^{-q^2/2}H_\alpha(q)\,
      \frac{\sinh[(E-b/2)q]}{\cosh(bq/2)} .
}
For every $q>0$ the integrand has the sign of $E-b/2$. The harvesting condition at this order is therefore
\eq{eq:harvesting_onset}{
    |X|>P \quad\Longleftrightarrow\quad E>\frac{\pi D}{4}
    \qquad(\alpha\geq0).
}
For $\alpha<0$, $H_\alpha$ becomes negative at sufficiently large $q$ and this sign argument fails.
The right-hand side of Eq.~\eqref{eq:harvesting_margin} still gives $(-X-P)/\lambda^2$, which equals $(|X|-P)/\lambda^2$ only where $X\leq0$, and it still vanishes identically at $E=b/2$. A negative value of $P$ signals that the linear approximation has broken down.

\end{document}